\documentclass{article}

\usepackage{PRIMEarxiv}

\usepackage[utf8]{inputenc} 
\usepackage[T1]{fontenc}    
\usepackage{hyperref}       
\usepackage{url}            
\usepackage{booktabs}       
\usepackage{amsfonts}       
\usepackage{nicefrac}       
\usepackage{microtype}      
\usepackage{graphicx}
\usepackage{tikz}
\usetikzlibrary{arrows.meta}
\usetikzlibrary{positioning}
\usetikzlibrary{backgrounds}
\usetikzlibrary{fit}
\usepackage{float}
\usepackage{placeins}
\usepackage{adjustbox}
\usepackage{amsmath}
\usepackage{amssymb}
\usepackage{booktabs}
\usepackage{multirow}
\usepackage{fancyhdr}       
\usepackage{graphicx}       
\graphicspath{{media/}}     

\title{Representation Learning for Security Alert Classification and Bidirectional Retrieval
}

\author{
  Joseph Casale \\
  IBM CISO
   \And
  Gloria Hwoang \\
  IBM CISO
}

\begin{document}
\maketitle

\begin{abstract}
Security Operations Centers (SOCs) triage large volumes of alerts generated by endpoint detection and response (EDR) systems. These alerts contain low-level artifacts such as command lines and process lineage, while the tickets written during investigation capture the analyst's reasoning and eventual verdict. We use 97,306 SOC tickets to train models for both alert classification and bidirectional retrieval between alerts and tickets. By jointly optimizing classification and contrastive learning, our dual-path model achieves 23.3\% Top-1 alert-to-ticket retrieval accuracy, compared to 3.7\% for an encoder trained on classification alone. In the reverse direction, the model achieves 62.9\% Top-1 accuracy. We also train a separate classifier that uses retrieved tickets as evidence, achieving a malicious-class F1 of 80.72\% and a PR-AUC of 0.854. In a blind case study, three SOC analysts rated the retrieved tickets 4.77 out of 5 for relevance and 4.63 out of 5 for investigative usefulness.
\end{abstract}


\section{Introduction}

\label{sec:intro}
Supporting Security Operations Centers (SOCs) through automation is a necessary development effort due to the volume of detections that must be triaged in large environments. Detections are often predictably raised due to repeatable false positive scenarios specific to the environment. Automation can assist in reducing the noise in the detections by filtering out false positives and also by enriching the investigative context through retrieval mechanisms. Alert classification seeks to predict whether suspected incident is benign or malicious to advise investigative priorities. 

Another challenge in large security networks is the process of accumulating relevant data for the incident. In this paper, we develop mechanisms for retrieving relevant data to provide analysts with leads. Information Retrieval (IR) systems often represent documents and queries as vectors and rank candidates by proximity in the vector space; these methods are referred to as Vector Space Models. Classical methods like TF-IDF\cite{salton1988tfidf} and BM25\cite{robertson2009bm25} are frequently used for lexical retrieval, but we find these methods to be inadequate and lacking in domain knowledge compared to more recent systems based in deep learning. Deep learning approaches use neural networks such as the transformer to encode the document and query into vector embeddings. Our work primarily develops in this direction.

Retrieval-Augmented Generation (RAG)\cite{lewis2020rag} can be used to ground predictions with the knowledge base and a Large Language Model's (LLM) inherent domain knowledge. We build a RAG baseline that gives the model a corpus of historical SOC tickets and forces a retrieval call before classifying each incoming alert as benign or malicious. Every prediction comes with the tickets that informed it, giving analysts a direct reference to the investigation history. We evaluate this baseline and discuss the cost and latency overhead it carries.

In this paper, we propose supervised approaches that jointly optimize alert classification and contrastive representation learning. The contrastive objective trains the encoder to bidirectionally map the embedding space of alerts and their associated SOC tickets towards each other, so that at inference the model can retrieve historically related tickets as an explainability mechanism alongside the classification, as well as surface relevant information for investigation purposes. We hypothesize that a joint formulation produces representations that encode the specialized semantic structure better than either approach used in isolation.

\section{Background and Related Work}
\label{sec:relwork}
Traditional rule-based systems for alert classification such as SNORT and Zeek (formerly Bro) rely on predefined signatures to flag known threats \cite{roesch1999snort,paxson1999bro}, but adapt poorly to evolving adversary behavior and require frequent manual updates, leaving limited coverage against novel activity\cite{sommer2010outside}. Anomaly-based detection addresses this gap by modeling normal behavior and surfacing deviations\cite{denning1987intrusion}, but tend to produce high false-positive rates.

Machine learning and deep learning methods are prominent for their ability to learn complex patterns directly from data\cite{buczak2015survey}. Kaddoura\cite{kaddoura2021classification} applies supervised classifiers to designed features to classify malicious and benign websites, demonstrating that well-chosen features and standard machine learning models can be effective for binary security screening. Ralbovský and Kotuliak\cite{ralbovsky2023early} show that deep learning over log event sequences can surface malicious activity early in an incident's lifecycle by explicitly capturing temporal dependencies. Ensemble methods such as Random Forest and Gradient Boosting have also been used to improve classification performance on security event features\cite{hu2016identifying}. This existing work demonstrates that machine learning approaches are capable of learning the domain-specific patterns for their task, but do not serve as general representations of the incident. 

The information retrieval community utilizes methods such as the aforementioned BM25 as well as more modern deep-learning supported algorithms such as SPLADE \cite{splade} to represent the lexical content of the document. These representations are used for subsequent retrieval with an algorithm such as approximate nearest-neighbor\cite{karpukhin2020dpr} with a corresponding embedding of the query. In the security domain, these representations have been used to fit linear regression models\cite{yumlembam2023android}. While these approaches utilize a general representation, they do not capture semantic relationships.

Embedding techniques such as Word2Vec\cite{mikolov2013word2vec} and Doc2Vec\cite{le2014doc2vec} represent events and log entries as dense vectors that capture semantic relationships beyond exact term overlap, and downstream classifiers are then trained on top of these richer feature spaces. More modern dense embedding models such as ModernBERT\cite{warner2024modernbert} are frequently used for downstream classification across domains of machine learning, as well as within the security domain\cite{baek2025automatic}. Class imbalance for the security detection classification problem poses a challenge, since rare attack events are underrepresented relative to benign traffic. CIA-EBE\cite{tran2023ciaebe} uses dense embeddings from Word2Vec and Doc2Vec to construct a dense embedding that addresses class imbalance by effectively super-sampling the minority class, which is used for benign vs malicious classification. 

These dense models can also be used for information retrieval tasks, where the goal is to retrieve semantically relevant documents. However, general purpose neural encoders often degrade in specialized domains where the material is not sufficiently represented in the training distribution\cite{gururangan2020dont}. SOC incident write-ups are dense with domain-specific terminology including Tactics, Techniques, and Procedures (TTPs) as well as analyst rationale that off-the-shelf embeddings capture poorly. There has been strong recent development in this direction like NV-Embed, but it relies on large language models which are expensive at this scale\cite{nvembed,nvretriever}.  NV-Embed learns a latent array of representations to serve as keys and values in an attention block. This may show promising techniques for this domain on smaller models as well; this is left to future work. 

Contrastive Learning is a highly studied approach towards generating representations that are explicitly made to be similar when considered to be a \textit{positive pair} and dissimilar outside of the pair\cite{chen2020simclr,khosla2020supcon}. In the security domain, previous work\cite{syslogcontrast} pre-trains and fine-tunes a BERT-based log anomaly detector with a contrastive objective, then at inference applies a KNN retrieval step over the learned embeddings, combining the classifier prediction and the retrieved neighbors through a weighted sum to decide whether a log sequence is normal or abnormal. This work demonstrates a retrieval component with a contrastive objective within security log information, though the retrieval acts as a post-hoc smoothing mechanism at inference rather than an objective trained alongside classification. Generally, prior work has treated representation learning and downstream classification as separate stages, or optimized a single objective in isolation. SecureBERT\cite{aghaei2023securebert} and SecureBERT2.0\cite{aghaei2025securebert2} aim to specialize in encoding security-related information and will be evaluated in our ablations. 

Retrieval-Augmented Generation (RAG) is a framework that supplies a large language model an external corpora instead of forcing it to rely on static parametric knowledge, with tool-augmented variants letting the model decide when to query a retrieval source under prompt control. Applied to triage, such systems can consult historical incidents when reasoning about a new alert, but introduce cost and latency overheads that are not always justified relative to a purpose-trained model\cite{yao2023react,gao2023retrieval}.

\section{Dataset}\label{dataset_sec}

We aim to perform two primary tasks: alert maliciousness classification,
and a retrieval task between the SOC tickets and security alerts for explainability and triage use. We work with a proprietary dataset of security tickets, each referring to endpoint detection and response (EDR) security alerts from CrowdStrike\cite{crowdstrike} and Uptycs\cite{uptycs}.
The dataset can be expressed as $\mathcal{D} = \{(a_i, t_i, y_i)\}$,
where $a_i$ and $t_i$ represent EDR alerts and SOC tickets respectively,
and $y_i \in \{0,1\}$ is a binary maliciousness label extracted from the SOC analyst writeup.
We process tickets by extracting work notes and descriptions, including MITRE ATT\&CK\cite{mitre_attack} codes, accumulating these features into a single text string in a \texttt{key=value} format, and enriching them with a summary from a WatsonX-hosted\cite{watsonx} \texttt{gpt-oss-120b} LLM. This LLM produces a structured output with four fields: a binary classification (true/false positive), a confidence level, a plain-language summary of the incident, and an explanation of the verdict. When a human analyst verdict is not populated, we use this classification as the ground-truth label, dropping rows where the LLM confidence is low. In our final dataset, 17.9\% of labels come from the human activity column and 82.1\% from this LLM fallback. The LLM fallback extracts the analyst's conclusion from the investigation notes, and is not used to do independent review. Manual review indicated that this process reliably recovered the documented verdicts in most cases.
Security alerts are processed by extracting fields such as predicted MITRE codes, shell commands, domains involved, and platform-generated summaries.

Due to a severe class imbalance with significantly more benign alerts than malicious ones, we employ oversampling to reduce this gap.
Given an oversample factor $\rho \in [0,1]$, the target minority
count is defined as
\begin{equation}
  \hat{N}_{\min} = N_{\min} + \rho\bigl(N_{\text{maj}} - N_{\min}\bigr),
\end{equation}
where $\rho = 0$ leaves the original distribution unchanged and
$\rho = 1$ fully balances the two classes.
We use $\rho = 0.75$ in all experiments, drawing additional
minority samples with replacement.
Oversampling is applied only to the training split.
We construct a challenging test set by splitting at the \emph{alert}
level, ensuring that all tickets linked to the same underlying alert
are assigned to the same partition, and no alert seen during training
appears in the test set to avoid contamination. Because of this, our test dataset is more challenging than a typical production environment which will contain previously seen alerts.

\begin{table}[H]
\centering
\caption{Dataset composition before and after training oversampling
($\rho=0.75$).}
\label{tab:dataset_splits}
\small
\setlength{\tabcolsep}{6pt}
\begin{adjustbox}{max width=\linewidth}
\begin{tabular}{@{}lr rrr rrr@{}}
\toprule
\multirow{2}{*}{\textbf{Split}}
& \multirow{2}{*}{\textbf{Distinct Alerts}}
& \multicolumn{3}{c}{\textbf{Before Oversampling}}
& \multicolumn{3}{c}{\textbf{After Oversampling}} \\
\cmidrule(lr){3-5}\cmidrule(lr){6-8}
& & Rows & Malicious & Mal. \%
  & Rows & Malicious & Mal. \% \\
\midrule
Training   & 34,689 & 78,317 & 7,073 & 9.03\%
                    & 126,442 & 55,200 & 43.66\% \\
Validation & 1,825  & 4,393  & 413   & 9.40\%
                    & 4,393   & 413    & 9.40\% \\
Test       & 8,404  & 14,596 & 1,370 & 9.39\%
                    & 14,596  & 1,370  & 9.39\% \\
\midrule
\textbf{Total} & 44,918 & 97,306 & 8,856 & 9.10\%
                        & 145,431 & 56,983 & 39.18\% \\
\bottomrule
\end{tabular}
\end{adjustbox}
\end{table}

Oversampling is applied exclusively to the training split. The retrieval knowledge base contains 82,710 unique, non-oversampled tickets corresponding to 36,514 distinct alerts. The knowledge base for RAG and RAC classification includes validation tickets, since the alerts from this dataset are not used for evaluation. The RAG pipeline applies additional necessary filtering described in
Section~\ref{sec:ragmethod}. For retrieval evaluation, we use the full train + test retrieval target dataset to simulate a larger challenging environment while evaluating only the test set for queries. Since we evaluate on the model's ability to find it's exact counterpart, this is not a leakage concern.

\section{Methods}
\subsection{RAG Architecture}
\label{sec:ragmethod}

The core idea for the RAG approach is that when a new EDR alert comes in, find the most similar tickets from past cases and ask a large language model to decide whether it looks malicious or benign based on those historical cases. The retrieved tickets serve directly as explanation enabling analysts to see which historical cases the decision was based on. We use this mechanism to compare to future retrieval approaches.

\begin{equation}
\text{Alert} \xrightarrow{\text{embed}} \text{Search} \xrightarrow{\;\text{top-}k\;} \text{Tickets} \xrightarrow{\text{LLM}} \text{Label}
\end{equation}

\begin{figure*}[t]
\centering
\includegraphics[width=\textwidth]{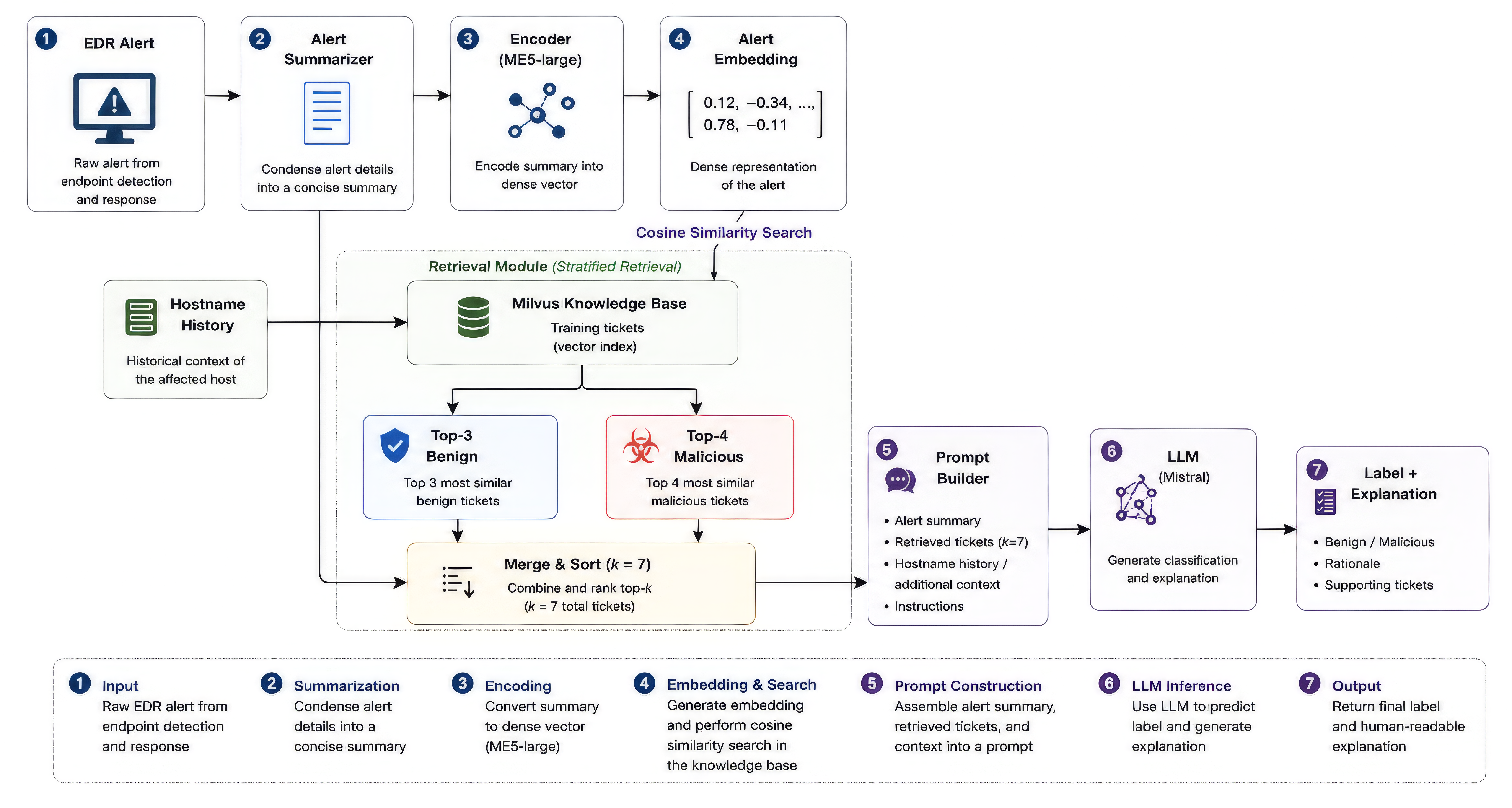}
\caption{RAG pipeline architecture. An incoming EDR alert is first summarized by the LLM, then encoded by \texttt{multilingual-e5-large} into an alert embedding. Cosine search over the Milvus knowledge base returns tickets via stratified retrieval: top-3 benign and top-4 malicious, which are merged and ranked by similarity score. Hostname history is injected as an additional prior. The prompt builder assembles all signals for the LLM (Mistral), which outputs a binary label and a reasoning trace grounded in the retrieved tickets.}
\label{fig:rag}
\end{figure*}

\paragraph{Knowledge base.}
We use the knowledge base described in section \ref{dataset_sec} in a Milvus Lite vector database\cite{milvus2021}. We find experimentally that this architecture is extremely sensitive when including samples with very low investigative context (<30 characters), so these examples are filtered out to improve performance. We suspect that the lower context increases the significance of boilerplate.

Each ticket is embedded with \texttt{multilingual\allowbreak-e5-large}\cite{wang2024me5} (1024-d, $\ell_2$-normalized) and indexed with IVF\_FLAT under an inner-product metric, which equals cosine similarity after normalization. We store both benign and malicious cases. Having malicious examples in the knowledge base gives the large language model positive evidence for malicious call, not just an absence of benign ones.

\paragraph{Pre-processing malicious tickets.}
One issue identified is that many malicious tickets have very short summaries. To make sure the large language model can still read them as malicious evidence, we prepend a short IOC header before inserting them into the knowledge base. The header consists of CVE IDs, file hashes, known malware family names (ransomware, coin-miner, cobalt strike, etc.), and confirmed action signals like device isolation, CSIRT escalation, and analyst-confirmed verdicts. This is done with negation-aware matching so like ``no isolation was performed'' doesn't get flagged malicious wrongly. Tickets with nothing extractable get a \texttt{[THIN SUMMARY]} tag so the large language model knows they are weak evidence upfront.

\paragraph{Stratified retrieval.}
Since the knowledge base is skewed benign, it is expected that a plain nearest-neighbor search will be biased to return benign tickets even for malicious queries. We run two separate searches per query, top-3 by similarity from the benign tickets and top-4 from the malicious one. Then we merge and sort by score. This gives the large language model $k=7$ tickets total with guaranteed malicious representation every time. For the case study, we simply use the top-5 without this favoring bias adjustment.

\paragraph{Hostname history.}
Before building the prompt, we check whether any retrieved ticket came from the same host as the incoming alert. If there are matches, we inject a note into the system prompt telling the LLM how many benign and malicious tickets exist for that host. In practice, hostname history is the single strongest signal. If a host has 10 prior benign tickets for the same alert type, that's nearly decisive.

\paragraph{LLM classification.}
We use \texttt{mistral-medium-2505}\cite{mistral2025medium} via IBM watsonx.ai (greedy decoding, temperature $= 0.0$, max 500 new tokens). The raw alert is first summarized by the large language model into a 3--7 sentence structured form to reduce noise from inconsistent payload formats across EDR solutions. The summarized alert and the 7 retrieved tickets are then fed into the classification prompt, where the model is asked to reason as a senior SOC analyst. The prompt tells the model to weight tickets by what their summaries actually say, not just their label. As an example, a ticket tagged BENIGN whose summary describes malware being quarantined should be read as weak malicious evidence. It also tells the model to lean malicious on a tiebreak only when there is real substantive evidence for it (a \texttt{[THREAT INDICATORS]} header, an explicit analyst verdict, or a described remediation action), and to default to malicious at low confidence when it has no useful precedent at all. The response includes a classification, a confidence level (very high / high / medium / low), the most relevant source ticket number, and 2--4 sentences of reasoning.
\paragraph{Explainability.}
The source ticket number and the reasoning text are surfaced directly to the analyst, along with the retrieved ticket that informed the verdict. This serves as an explainability mechanism for the analyst.

\usetikzlibrary{arrows.meta,calc,positioning}

\newif\ifModelArchWide  \ModelArchWidetrue

\newcommand{\ModelArchFont}{\small}   
\newcommand{\ModelArchXStep}{2.7}     
\newcommand{\ModelArchYStep}{1.55}    

\newcommand{\ContrastiveDualPathLabel}{fig:contrastive-dual-path}
\newcommand{\ContrastiveSinglePathLabel}{fig:contrastive-single-path}

\newcommand{\ContrastiveDualPathCaption}{%
  \textbf{\textsc{ContrastiveDualPathClassifier}.}
  A weight-tied encoder $\phi_{\mathrm{enc}}$ embeds the alert $a$---and, in training
  only, the paired ticket $t$---to CLS vectors $\mathbf{a},\mathbf{t}$. An auxiliary
  transformer $\phi_{\mathrm{trans}}$ predicts a ticket embedding
  $\mathbf{t}_p=\phi_{\mathrm{trans}}(\mathbf{a})$, and a Bernoulli gate feeds the
  classifier the real $\mathbf{t}$ with probability $p$ and $\mathbf{t}_p$ otherwise.
  Annealing $p$ from $p_{\mathrm{start}}$ to $p_{\mathrm{end}}$ weans the model off the
  ticket, which is unavailable at inference. The classifier scores
  $[\mathbf{a}\,\Vert\,\tilde{\mathbf{t}}]$ under $\mathcal{L}_{\mathrm{cls}}$, while
  $\mathcal{L}_{\mathrm{con}}$ pulls $\mathbf{t}_p$ toward the stop-gradient target
  $\mathbf{t}$ at temperature $\tau$.
  \emph{Solid} paths run at training and inference; \emph{dashed} paths are
  training-only.}

\newcommand{\ContrastiveSinglePathCaption}{%
  \textbf{\textsc{ContrastiveSinglePathClassifier}.}
  The same weight-tied encoder $\phi_{\mathrm{enc}}$ and a shared projection head $g$
  map the alert and ticket into the contrastive space $\mathbb{R}^{d_z}$ at train-time only. Classification is done directly on $\mathbf{a}$ ($d\!\rightarrow\!2$) under $\mathcal{L}_{\mathrm{cls}}$, and ticket
  supervision enters only through the symmetric in-batch term
  $\mathcal{L}_{\mathrm{con}}(\mathbf{z}_a,\mathbf{z}_t;\tau)$. Both models minimize
  $\mathcal{L}=\lambda_{\mathrm{cls}}\mathcal{L}_{\mathrm{cls}}
  +\lambda_{\mathrm{con}}\mathcal{L}_{\mathrm{con}}$ over the same encoder, isolating
  the effect of the predicted-ticket pathway.
  \emph{Solid} paths run at training and inference; \emph{dashed} paths are
  training-only.}

\definecolor{maIO}{RGB}{110,116,124}   
\definecolor{maEnc}{RGB}{45,102,163}    
\definecolor{maTrans}{RGB}{33,131,128}  
\definecolor{maGate}{RGB}{200,120,30}   
\definecolor{maHead}{RGB}{124,86,160}   
\definecolor{maLoss}{RGB}{80,80,88}     

\tikzset{
  modelarch/.style={
    every node/.append style={font=\ModelArchFont},
    >={Stealth[length=5pt,width=4.5pt]},
    line width=0.6pt,
    node/.style     ={},
    box/.style      ={rectangle, rounded corners=2.5pt, draw, align=center,
                      inner sep=4pt, minimum height=8.5mm, minimum width=15mm,
                      line width=0.7pt},
    io/.style       ={box, draw=maIO,    fill=maIO!7},
    enc/.style      ={box, draw=maEnc,   fill=maEnc!9,  minimum width=17mm},
    trans/.style    ={box, draw=maTrans, fill=maTrans!10, minimum width=17mm},
    gate/.style     ={box, draw=maGate,  fill=maGate!14},
    head/.style     ={box, draw=maHead,  fill=maHead!9},
    emb/.style      ={circle, draw=maIO!80, fill=maIO!5, inner sep=1.5pt,
                      minimum size=8.5mm, line width=0.6pt},
    loss/.style     ={rectangle, rounded corners=2.5pt, draw=maLoss, dashed,
                      fill=none, inner sep=4pt, minimum height=8.5mm,
                      minimum width=12mm, text=maLoss},
    flow/.style     ={-{Stealth[length=5pt,width=4.5pt]}, draw=black!78,
                      line width=0.75pt, rounded corners=2pt},
    trainonly/.style={-{Stealth[length=5pt,width=4.5pt]}, draw=maLoss!85,
                      line width=0.7pt, dashed, rounded corners=2pt},
    tie/.style      ={{Stealth[length=4pt]}-{Stealth[length=4pt]}, draw=black!40,
                      line width=0.55pt, dashed},
    lbl/.style      ={text=black!58, inner sep=1.5pt, fill=white,
                      fill opacity=0.85, text opacity=1},
    note/.style     ={text=maIO, font=\ModelArchFont, inner sep=1pt},
  }
}

\newcommand{\ModelArchFloatWrap}[3]{%
  \ifModelArchWide\def\ModelArchEnvName{figure*}\else\def\ModelArchEnvName{figure}\fi
  \expandafter\csname\ModelArchEnvName\endcsname[t]%
    \centering
    #1\par\medskip
    \caption{#2}%
    \label{#3}%
  \expandafter\csname end\ModelArchEnvName\endcsname
}

\newcommand{\ContrastiveDualPathTikz}{%
\begin{tikzpicture}[modelarch,
    x=\ModelArchXStep cm, y=\ModelArchYStep cm]

  \node[io]    (xa)   at (0,2)      {Alert\\$a$};
  \node[enc]   (enca) at (1.15,2)   {$\phi_{\mathrm{enc}}$};
  \node[emb]   (a)    at (2.15,2)   {$\mathbf{a}$};
  \node[head]  (cat)  at (3.15,2)   {$[\mathbf{a}\,\Vert\,\tilde{\mathbf{t}}]$};
  \node[head]  (clf)  at (4.30,2)   {Linear\\$2d\!\to\!2$};
  \node[loss]  (lcls) at (5.35,2)   {$\mathcal{L}_{\mathrm{cls}}$};

  \node[trans] (tf)   at (1.15,1)   {$\phi_{\mathrm{trans}}$};
  \node[emb]   (tp)   at (2.15,1)   {$\mathbf{t}_p$};
  \node[gate]  (gate) at (3.15,1)   {gate$_p$};

  \node[io]    (xt)   at (0,0)      {Ticket\\$t$};
  \node[enc]   (enct) at (1.15,0)   {$\phi_{\mathrm{enc}}$};
  \node[emb]   (t)    at (2.15,0)   {$\mathbf{t}$};
  \node[loss]  (lcon) at (2.15,0.5) {$\mathcal{L}_{\mathrm{con}}$};

  \draw[flow] (xa)   -- (enca);
  \draw[flow] (enca) -- (a);
  \draw[flow] (a)    -- (cat);
  \draw[flow] (cat)  -- (clf);
  \draw[trainonly] (clf) -- (lcls);

  \draw[flow] (enca) -- (tf);
  \draw[flow] (tf)   -- (tp);
  \draw[flow] (tp)   -- (gate);
  \draw[flow] (gate) -- node[lbl,pos=0.5]{$\tilde{\mathbf{t}}$} (cat);

  \draw[trainonly] (xt)   -- (enct);
  \draw[trainonly] (enct) -- (t);
  \draw[trainonly] (tp)   -- (lcon);          
  \draw[trainonly] (t)    -- (lcon);          
  \draw[trainonly] (t.east) -| (gate.south);  

  \draw[tie] (enca.west) to[out=180,in=180,looseness=1.1]
             node[note,left=1pt]{tied} (enct.west);
\end{tikzpicture}%
}

\newcommand{\ContrastiveDualPathFigure}{%
  \ModelArchFloatWrap{\ContrastiveDualPathTikz}
                     {\ContrastiveDualPathCaption}
                     {\ContrastiveDualPathLabel}%
}

\newcommand{\ContrastiveSinglePathTikz}{%
\begin{tikzpicture}[modelarch,
    x=\ModelArchXStep cm, y=\ModelArchYStep cm]

  \node[io]    (xa)   at (0,1.55)    {Alert\\$a$};
  \node[enc]   (enca) at (1.25,1.55) {$\phi_{\mathrm{enc}}$};
  \node[emb]   (a)    at (2.45,1.55) {$\mathbf{a}$};

  \node[head]  (clf)  at (3.70,2.35) {Linear\\$d\!\to\!2$};
  \node[loss]  (lcls) at (5.00,2.35) {$\mathcal{L}_{\mathrm{cls}}$};

  \node[head]  (pa)   at (3.70,1.55) {$g$};
  \node[emb]   (za)   at (5.00,1.55) {$\mathbf{z}_a$};

  \node[io]    (xt)   at (0,0)       {Ticket\\$t$};
  \node[enc]   (enct) at (1.25,0)    {$\phi_{\mathrm{enc}}$};
  \node[emb]   (t)    at (2.45,0)    {$\mathbf{t}$};
  \node[head]  (pt)   at (3.70,0)    {$g$};
  \node[emb]   (zt)   at (5.00,0)    {$\mathbf{z}_t$};

  \node[loss]  (lcon) at (5.00,0.775){$\mathcal{L}_{\mathrm{con}}$};

  \draw[flow] (xa)   -- (enca);
  \draw[flow] (enca) -- (a);
  \draw[flow] (a.north) |- (clf.west);
  \draw[trainonly] (clf) -- (lcls);

  \draw[trainonly] (a)  -- (pa);
  \draw[trainonly] (pa) -- (za);
  \draw[trainonly] (xt)   -- (enct);
  \draw[trainonly] (enct) -- (t);
  \draw[trainonly] (t)    -- (pt);
  \draw[trainonly] (pt)   -- (zt);
  \draw[trainonly] (za) -- (lcon);
  \draw[trainonly] (zt) -- (lcon);

  \draw[tie] (enca.west) to[out=180,in=180,looseness=1.1]
             node[note,left=1pt]{tied} (enct.west);
  \draw[tie] (pa.south) -- node[note,right=1pt]{tied} (pt.north);
\end{tikzpicture}%
}

\newcommand{\ContrastiveSinglePathFigure}{%
  \ModelArchFloatWrap{\ContrastiveSinglePathTikz}
                     {\ContrastiveSinglePathCaption}
                     {\ContrastiveSinglePathLabel}%
}

\label{sec:supervisedmethod}
\subsection{Supervised Approaches for Classification and Retrieval}

This problem of detection volume presents an opportunity of training supervised models on historical decisions. One supervised objective will be the binary classification of alerts into malicious versus benign categories, with the additional requirement that the decisions be interpretable by analysts. 

Supervised classification in the context of alert classification maps the features derived from a detection to a binary label of malicious or benign. Formally, let $x \in \mathbb{R}^d$ denote a feature representation of an alert, and $y \in \{0,1\}$ denote its label, where $y=1$ corresponds to a malicious alert. The goal is to learn a function $f(x) \rightarrow [0,1]$ that approximates $P(y=1 \mid x)$. It is preferred that analysts can interpret the prediction as a probability of maliciousness for prioritization. Simple neural classification methods do not necessarily meet this requirement, but equally simple techniques such as temperature scaling have been shown to improve this\cite{guo2017calibration}.

Having a strong historical context in a large organization provides a labeled dataset, but labels are often noisy due to evolving threat definitions and the unstructured human-input nature of SOC tickets; class imbalance is also severe, with benign alerts dominating. Additionally, models trained on historical data may generalize poorly to novel attack patterns.

Prior work addresses these issues using a range of supervised models, including tree-based ensembles, linear models, and neural networks, combined with techniques such as reweighting, resampling, and regularization. There is also increasing emphasis on explainability to support analyst trust and triage efficiency, typically via feature attribution methods that highlight the drivers of individual predictions \cite{lundberg2017shap}.

In this work, we adopt a supervised formulation as a core component of our approach. We use a computationally efficient supervised model that achieves comparable classification performance while significantly reducing operational cost compared to the RAG method. Additionally, we develop an explainability mechanism that relies on Information Retrieval (IR) techniques to suggest related real SOC tickets as justification for the classification. This explainability method proves to be highly effective, and can be used to provide immediate context at detection, or ticket creation time.

\subsection{Pretraining}
We use pretrained language models as the base of our approach, specifically ModernBERT\cite{warner2024modernbert} and NeoBERT\cite{breton2025neobert}, which are trained on large-scale corpora and provide strong general-purpose text representations. We adapt these models to the security domain via additional pretraining on unlabeled alert data using a masked language modeling (MLM)\cite{devlin2019bert} training objective to capture domain-specific training signals. This provides use for the large quantity of unlabeled security alerts produced by EDR platforms. Prior work has shown that such domain-adaptive pretraining improves downstream performance in specialized domains, including cybersecurity \cite{ranade2021cybert}.

We emphasize that this pretraining step is intentionally limited in scope: we perform a small number of additional training epochs with conservative hyperparameters to avoid overfitting to organization-specific artifacts while still improving domain alignment. The resulting models serve as initialization for the supervised classification stage described in subsequent sections.

\begin{figure}[h]
  \centering
  \begin{minipage}[t]{0.48\columnwidth}
    \centering
    \includegraphics[width=\linewidth]{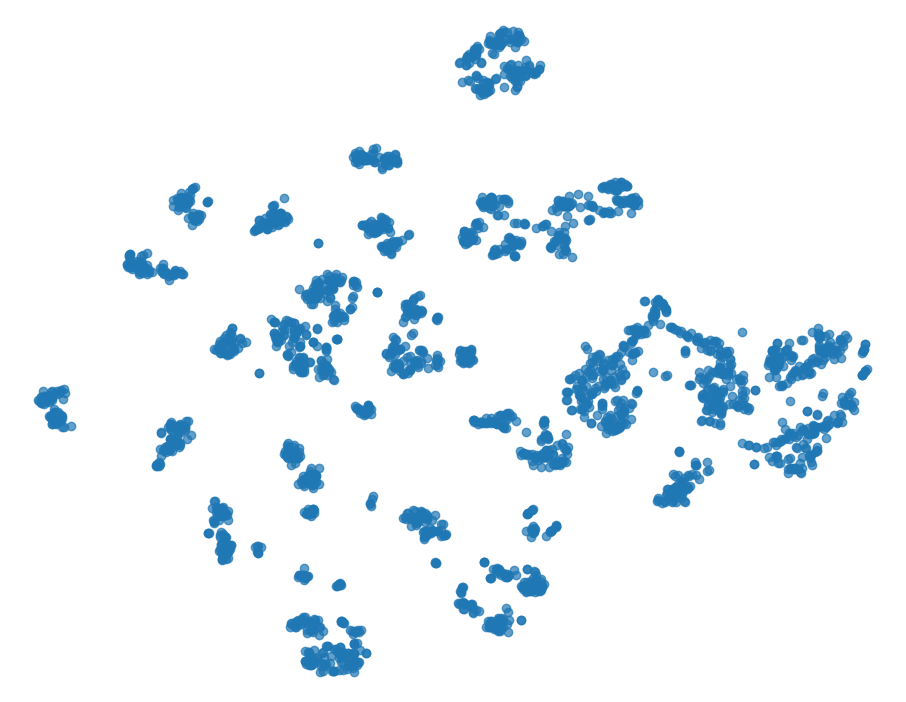}
    \caption*{(a) Base NeoBERT}
  \end{minipage}
  \hfill
  \begin{minipage}[t]{0.48\columnwidth}
    \centering
    \includegraphics[width=\linewidth]{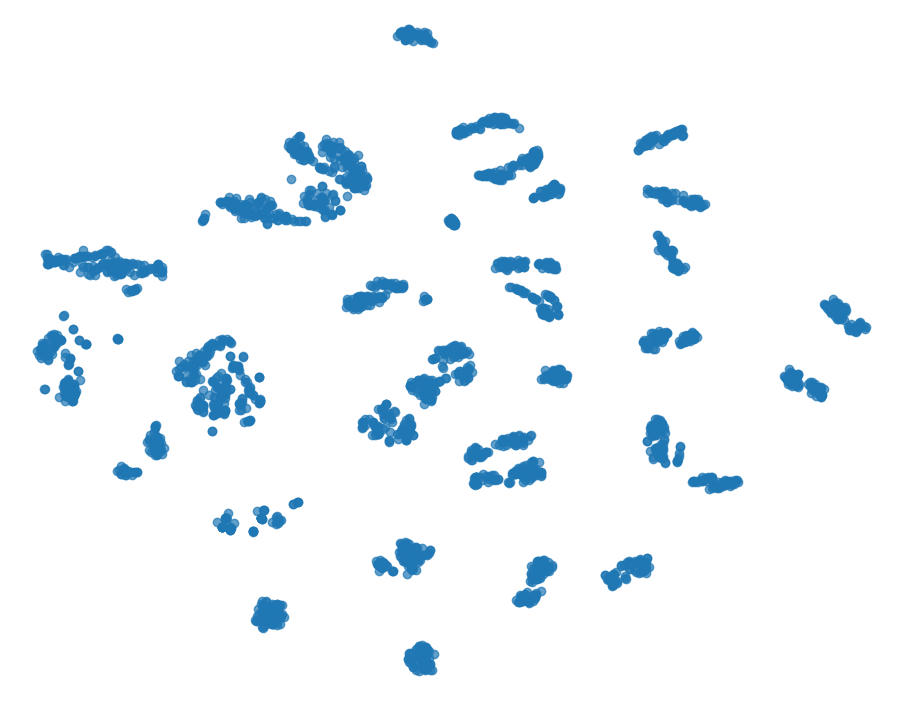}
    \caption*{(b) Fine-tuned NeoBERT}
  \end{minipage}
  \caption{t-SNE projections of security alert embeddings before and after
           domain-adaptive MLM fine-tuning.}
  \label{fig:tsne}
\end{figure}

Figure~\ref{fig:tsne} contrasts the t-SNE projections of security alert
embeddings produced by the base NeoBERT model and its domain-adaptively
fine-tuned counterpart.
In the base model (Figure~\ref{fig:tsne}a), embeddings project onto clear clusters, but these clusters are poorly defined in some regions.
Following domain-adaptive MLM fine-tuning, the projected embeddings (Figure~\ref{fig:tsne}b) exhibit more compact clusters and greater separation between some groups.

\subsection{Baseline Method}
For our baseline method, we train a straight-shot classifier with our fine-tuned NeoBERT using a simple cross-entropy loss. Using this same model, we generate an embedding $t$ for all SOC tickets and index them into a FAISS\cite{johnson2021faiss} vector store. At inference time, we retrieve the most similar ticket by encoding the alert with the encoder to generate the vector $t_p$. The goal is to retrieve the ticket (which contains notes regarding the investigation and justification for 'malicious' or 'benign') that corresponds to the alert, and this is considered to be our explainability mechanism. 
All embeddings in every approach are $\ell_2$-normalized for stability. 

\subsection{Contrastive Dual-Path Approach}
Contrastive learning trains with an objective of encouraging similarity between representations considered to be \emph{positive pairs}, and dissimilarity between \emph{negative pairs}. Let $x_i$ denote an input and $z_i = f(x_i)$ its embedding. A \emph{positive pair} $(x_i, x_j)$ consists of related examples, while a \emph{negative pair} $(x_i, x_k)$ consists of unrelated examples.

The dual-path approach addresses the challenge of learning both discriminative alert representations for classification and ticket-aligned representations. This method employs a dual-encoder architecture where a primary encoder processes both alerts and tickets, while a secondary lightweight transformer learns to predict ticket embeddings directly from alert representations.

\paragraph{Architecture.} Let $\phi_{\text{enc}}$ denote the shared encoder (e.g., NeoBERT) and $\phi_{\text{trans}}$ denote the alert transformer module. Given an alert $a$ and its corresponding ticket $t$, we compute:

\begin{align}
\mathbf{a} &= \phi_{\text{enc}}(a) \in \mathbb{R}^d \\
\mathbf{t} &= \phi_{\text{enc}}(t) \in \mathbb{R}^d \\
\mathbf{t}_p &= \phi_{\text{trans}}(\mathbf{a}) \in \mathbb{R}^d
\end{align}

where $\mathbf{a}$ and $\mathbf{t}$ are the CLS token embeddings from the encoder, and $\mathbf{t}_p$ is the predicted ticket embedding from the transformer.

\ContrastiveDualPathFigure

\paragraph{Training Objective.} The model is trained with a composite loss that balances contrastive alignment and classification performance:

\begin{equation}
\mathcal{L}_{\text{dp}} = \lambda_{\text{contrast}} \mathcal{L}_{\text{contrast}} + \lambda_{\text{class}} \mathcal{L}_{\text{CE}}
\end{equation}

where $\lambda_{\text{contrast}}$ and $\lambda_{\text{class}}$ are weighting hyperparameters. We experiment with various weight configurations, typically using $\lambda_{\text{contrast}} \in [0.25, 0.45]$ and $\lambda_{\text{class}} \in [0.55, 0.75]$.

All of these experiments are split across two Nvidia A100 GPUs for an effective contrastive batch size of 48.

\paragraph{Contrastive Loss.}
We employ a symmetric InfoNCE \cite{infonce2018cpc} contrastive loss to encourage the predicted ticket embedding $\mathbf{t}_p$ to align with the corresponding ground-truth ticket embedding $\mathbf{t}$. Given a batch of $N$ normalized embedding pairs, the overall contrastive objective is

\begin{equation}
\mathcal{L}_{\mathrm{contrast}}
=
\frac{1}{2}
\left(
\mathcal{L}_{p\rightarrow t}
+
\mathcal{L}_{t\rightarrow p}
\right),
\end{equation}

where

\begin{align}
\mathcal{L}_{p\rightarrow t}
&=
-\frac{1}{N}
\sum_{i=1}^N
\log
\frac{
\exp\left(
\mathrm{sim}(\mathbf{t}_{p,i},\mathbf{t}_i)/\tau
\right)
}{
\sum_{j=1}^N
\exp\left(
\mathrm{sim}(\mathbf{t}_{p,i},\mathbf{t}_j)/\tau
\right)
},
\\[1ex]
\mathcal{L}_{t\rightarrow p}
&=
-\frac{1}{N}
\sum_{i=1}^N
\log
\frac{
\exp\left(
\mathrm{sim}(\mathbf{t}_i,\mathbf{t}_{p,i})/\tau
\right)
}{
\sum_{j=1}^N
\exp\left(
\mathrm{sim}(\mathbf{t}_i,\mathbf{t}_{p,j})/\tau
\right)
}.
\end{align}

Here, $\mathrm{sim}(\cdot,\cdot)$ denotes cosine similarity between $\ell_2$-normalized embeddings, $\tau\in[0.1,0.125]$ is the temperature parameter, and $N$ is the batch size. The two terms correspond to using the predicted embeddings and target embeddings, respectively, as anchors while contrasting against all other examples in the batch. Cosine similarity is a symmetric operation, thus the numerator remains unchanged, but the anchor changes in each formulation, similar to the loss used by CLIP\cite{radford2021clip}.

\paragraph{Classification Loss.} During training, we employ a curriculum learning strategy where the model probabilistically uses either the true ticket embedding $\mathbf{t}$ or the predicted embedding $\mathbf{t}_p$:

\begin{equation}
\mathbf{h}_i = 
\begin{cases}
[\mathbf{a}_i; \mathbf{t}_i] & \text{with probability } p_{\text{real}} \\
[\mathbf{a}_i; \mathbf{t}_{p,i}] & \text{with probability } 1 - p_{\text{real}}
\end{cases}
\end{equation}

where $[\cdot;\cdot]$ denotes concatenation. The classification loss is then:

\begin{equation}
\mathcal{L}_{\text{CE}} = -\frac{1}{N}\sum_{i=1}^{N} \sum_{c=0}^{1} \mathbb{1}[y_i = c] \log p(y_i = c | \mathbf{h}_i)
\end{equation}

The probability $p_{\text{real}}$ is annealed during training from a high initial value (typically 0.85-0.9) to a low final value (0.05-0.15) over the course of training, gradually forcing the model to rely more on predicted ticket embeddings. We select the latest epoch to evaluate for this model type. 

\paragraph{Focal Loss Variant.} For imbalanced datasets, we implement a focal loss variant for the classification objective:

\begin{equation}
\mathcal{L}_{\text{CE}}^{\text{focal}} = -\sum_{i=1}^{N} \alpha_i (1 - p_i)^\gamma \sum_{c=0}^{1} \mathbb{1}[y_i = c] \log p(y_i = c | \mathbf{h}_i)
\end{equation}
where

\begin{equation}
\alpha_i =
\begin{cases}
\alpha & \text{if } y_i=1,\\
1-\alpha & \text{if } y_i=0,
\end{cases}
\end{equation}

 $\alpha \in [0.4, 0.6]$ is a class-balancing weight and $\gamma \in [2.0, 3.0]$ is the focusing parameter that down-weights the easiest examples.

\paragraph{Architectural Variations.} We experiment with several architectural configurations:

\begin{itemize}
\item \textbf{Transformer Input Mode}: The alert transformer $\phi_{\text{trans}}$ can process either token sequences directly (\texttt{tokens}) or pre-computed embeddings from the encoder (\texttt{embedding}). When using token mode, $\mathbf{t}_p = \phi_{\text{trans}}(a)$; in embedding mode, $\mathbf{t}_p = \phi_{\text{trans}}(\mathbf{a})$.

\item \textbf{Ticket Encoding}: The true ticket embedding $\mathbf{t}$ can be computed using either the shared encoder $\phi_{\text{enc}}$ or the alert transformer $\phi_{\text{trans}}$.

\item \textbf{Gradient Control}: To prevent conflicting training objectives, we optionally detach gradients from the true ticket embeddings during contrastive loss computation. This ensures that only the alert transformer $\phi_{\text{trans}}$ is optimized for ticket prediction while the encoder $\phi_{\text{enc}}$ focuses on classification.

\item \textbf{Base vs Modern Ticket Head.} We experiment with using the standard PyTorch transformer implementation for $\phi_{\text{trans}}$, as well as a modern variant employing RoPE encoding\cite{rope}, SwiGLU activations\cite{SwiGLU}, QK Normalization\cite{qk_norm}, RMSNorm, and FlashAttention-2\cite{flash_attention2}.
\end{itemize}

\paragraph{Inference.} At inference time, only the alert is available. The model computes $\mathbf{a} = \phi_{\text{enc}}(a)$ and $\mathbf{t}_p = \phi_{\text{trans}}(\mathbf{a})$ (or $\mathbf{t}_p = \phi_{\text{trans}}(a)$ in token mode), then performs classification using $[\mathbf{a}; \mathbf{t}_p]$. The predicted ticket embedding $\mathbf{t}_p$ can be used for retrieval-based explainability via approximate nearest neighbor search over the ticket embedding space.

\subsection{Contrastive Single-Path Approaches} 
\ContrastiveSinglePathFigure

We utilize contrastive learning to encourage similarity between alert embeddings $t_p$ and their corresponding security ticket embeddings $t$. We then can train the classification and contrastive objective in parallel. During inference time, we use $t_p$ to perform an Approximate Nearest Neighbor (ANN) search on the vector store of all encoded SOC tickets for our explainability mechanism.

We use the InfoNCE loss formulation for all of our contrastive approaches:
\[
\mathcal{L}_i = - \log \frac{\exp(\mathrm{sim}(z_i, z_j)/\tau)}{\exp(\mathrm{sim}(z_i, z_j)/\tau) + \sum_{k} \exp(\mathrm{sim}(z_i, z_k)/\tau)}
\]
where $(i,j)$ is a positive pair, $k$ indexes negative samples, $\mathrm{sim}(\cdot,\cdot)$ is a similarity function (e.g., cosine similarity), and $\tau$ is a temperature parameter.

\subsubsection{Asymmetric Contrastive Approach}
Jointly optimizing contrastive alignment and classification can introduce competing gradient updates when both objectives share the same encoder\cite{yu2020gradient,liu2021cagrad,wu2024mote}. Unlike traditional contrastive learning that treats all same-class pairs as positives, this asymmetric formulation only creates positive pairs between False Positive (FP) alerts and their corresponding tickets, while treating True Positive (TP) pairs as negatives. We hypothesize that this approach will improve retrieval performance over a straight-shot classifier, while reducing the potential conflicting training objectives between retrieval and classification.

Given a batch of ticket-alert pairs $(t_i, a_i)$ with labels $y_i \in \{0, 1\}$ (where 0 = FP, 1 = TP), we compute a bidirectional loss:

\begin{equation}
\mathcal{L}_{\text{asym}} = \frac{1}{2}\left(\mathcal{L}_{t \rightarrow a} + \mathcal{L}_{a \rightarrow t}\right)
\end{equation}

where the directional losses are:

\begin{equation}
\mathcal{L}_{t \rightarrow a} = -\frac{1}{|FP|} \sum_{i: y_i=0} \log \frac{\exp(\mathrm{sim}(a_i, t_i)/\tau)}{\sum_{j=1}^{N} \exp(\mathrm{sim}(a_j, t_i)/\tau)}
\end{equation}

\begin{equation}
\mathcal{L}_{a \rightarrow t}
=
-\frac{1}{|FP|}
\sum_{i:y_i=0}
\log
\frac{
\exp\left(\mathrm{sim}(a_i,t_i)/\tau\right)
}{
\sum_{j=1}^{N}
\exp\left(\mathrm{sim}(a_i,t_j)/\tau\right)
}
\end{equation}

Here, $|FP|$ denotes the number of FP samples in the batch, $\mathrm{sim}(\cdot,\cdot)$ is cosine similarity, and $\tau=0.125$ is the temperature parameter. The loss encourages FP tickets to match their corresponding FP alerts while pushing away from all other samples (including TP pairs).

We also implement a focal loss variant with modulation factor $\gamma=1.25$, which we find experimentally to yield the best minority class performance:

\begin{equation}
\mathcal{L}_{\text{focal}} = -\frac{1}{|FP|} \sum_{i: y_i=0} (1 - p_i)^\gamma \log p_i
\end{equation}

where $p_i$ is the probability assigned to the positive pair. The focal term $(1-p_i)^\gamma$ down-weights easy examples and focuses learning on hard negatives.

Lastly, this approach also incorporates a simple cross-entropy loss term into the final objective: 
\begin{equation}
\mathcal{L}_{\text{total}} = \lambda_{\text{contrast}} \mathcal{L}_{\text{asym}} + \lambda_{\text{class}} \mathcal{L}_{\text{CE}}
\end{equation}

where $\mathcal{L}_{\text{CE}} = -\sum_{i=1}^{N} \sum_{c=0}^{1} \mathbb{1}[y_i = c] \log p(y_i = c | a_i)$ is the standard cross-entropy loss computed on alert embeddings, and $\lambda_{\text{contrast}} = 0.3$, $\lambda_{\text{class}} = 0.7$ balance the two objectives. 
We hypothesize that this approach will encourage strong retrieval performance while encouraging a less conflicting contrastive training objective than a naive contrastive approach since it will encourage separation by classes. 

All of these experiments are split across two Nvidia A100 GPUs for an effective contrastive batch size of 52.

\subsubsection{Multi-view Contrastive Approach}

The multi-view contrastive approach treats tickets and alerts as two different ``views'' of the same security incident. The objective combines a cross-view alignment loss with a same-class supervised contrastive loss.

\paragraph{Cross-View Loss.}
The cross-view loss encourages each ticket embedding to align with its corresponding alert embedding. Given a batch of $N$ ticket embeddings $\{t_i\}_{i=1}^N$ and alert embeddings $\{a_i\}_{i=1}^N$, we define

\begin{equation}
\mathcal{L}_{\mathrm{cross}}
=
-\frac{1}{N}
\sum_{i=1}^{N}
\log
\frac{
\exp\left(
\mathrm{sim}(t_i,a_i)/\tau
\right)
}{
\sum_{j=1}^{N}
\exp\left(
\mathrm{sim}(t_i,a_j)/\tau
\right)
},
\end{equation}

where $\mathrm{sim}(\cdot,\cdot)$ denotes cosine similarity between $\ell_2$-normalized embeddings and $\tau$ is the temperature parameter.

\paragraph{Same-Class Loss.}
To encourage semantically similar incidents to cluster together, we concatenate ticket and alert embeddings,

\begin{equation}
\mathbf{F}
=
[f_1,\ldots,f_{2N}]
=
[t_1,\ldots,t_N,a_1,\ldots,a_N],
\end{equation}

with corresponding labels

\begin{equation}
\mathbf{Y}
=
[y_1,\ldots,y_{2N}]
=
[y_1,\ldots,y_N,y_1,\ldots,y_N].
\end{equation}

For each anchor embedding $f_i$, all embeddings sharing the same class label are treated as positive examples while self-pairs are excluded. The probability assigned to embedding $f_j$ is

\begin{equation}
p_{ij}
=
\frac{
\exp\left(
\mathrm{sim}(f_i,f_j)/\tau
\right)
}{
\sum_{k\neq i}
\exp\left(
\mathrm{sim}(f_i,f_k)/\tau
\right)
},
\end{equation}

where $j\neq i$. The same-class contrastive loss is then

\begin{equation}
\mathcal{L}_{\mathrm{same}}
=
-\frac{1}{2N}
\sum_{i=1}^{2N}
\frac{
\sum\limits_{\substack{j\neq i \\ y_j=y_i}}
\log p_{ij}
}{
\sum\limits_{\substack{j\neq i \\ y_j=y_i}}1
}.
\end{equation}

Thus, each embedding acts as an anchor and is encouraged to assign high similarity to all embeddings belonging to the same class while contrasting against embeddings from the opposite class. This seeks to encourage an embedding space where tickets and their corresponding alerts of the same class cluster together. 

\paragraph{Combined Objective.}
The overall multi-view objective is

\begin{equation}
\mathcal{L}_{\mathrm{multi}}
=
\lambda_{\mathrm{cross}}
\mathcal{L}_{\mathrm{cross}}
+
\lambda_{\mathrm{same}}
\mathcal{L}_{\mathrm{same}},
\end{equation}

where $\lambda_{\mathrm{cross}}=\lambda_{\mathrm{same}}=1.0$. A focal variant is also implemented, in which each positive pair is weighted by $(1-p)^\gamma$ with $\gamma=1.01$ and focal scaling factor $\alpha=1$.

\subsubsection{Distributed Training}

Since InfoNCE cannot be decomposed within a batch with gradient accumulation naively, both approaches use PyTorch Distributed Data Parallel with a custom \texttt{GatherLayer} autograd function that gathers embeddings from all GPUs before computing the contrastive loss.\cite{chen2020simclr} This creates an effective batch size of $N_{\text{local}} \times N_{\text{GPUs}}$, improving negative sample quality while maintaining per-GPU memory efficiency. An alternative method implementing gradient accumulation for InfoNCE loss may be used to experiment with arbitrarily large effective batch-sizes\cite{kim2024contaccum}, but this is left for future work. 

\subsection{Retrieval-Augmented Classification}
\label{sec:rac}

Lastly, we experiment with a deep learning analogue to the RAG
approach. Given the retrieval performance of the dual-path approach
discussed in Section~\ref{sec:eval}, we use its trained retriever
to provide historical SOC tickets as evidence for a separately
trained classifier.

Retrieval-Augmented Classification (RAC) seeks to estimate
$p(y_i=c \mid \mathbf{h}_{a,i}, \mathbf{h}_{e,i})$, where
$\mathbf{h}_{a,i}$ represents the incoming alert and
$\mathbf{h}_{e,i}$ represents the aggregated evidence retrieved
from historical SOC tickets.

\paragraph{Evidence Retrieval.}
Given an alert $a_i$, the frozen dual-path retriever generates
a predicted ticket embedding $\mathbf{t}_{p,i}$. We retrieve the
$K$ most similar tickets from the knowledge base corpus from section \ref{dataset_sec}
using cosine similarity. We retain the similarity
score $s_{ij}$ for each retrieved ticket $t_j \in \mathcal{R}_i$.
The retriever remains frozen throughout classifier training.

\paragraph{Evidence Encoding.}
We use a shared ModernBERT encoder $\phi_{\text{class}}$ to encode the alert and retrieved tickets:

\begin{align}
\mathbf{h}_{a,i} &=
\phi_{\text{class}}(a_i), \\
\mathbf{h}_{ij} &=
\phi_{\text{class}}([a_i \,;\, t_j]).
\end{align}

Encoding each pair jointly allows the classifier to capture token-level interactions between the alert and the historical investigation.

\paragraph{Evidence Aggregation.}
We aggregate the retrieved evidence using an attention mechanism. The alert representation serves
as the query, while the alert-ticket pair representations provide
the keys and values:

\begin{align}
\mathbf{q}_i &= W_q \mathbf{h}_{a,i}, \\
\mathbf{k}_{ij} &= W_k \mathbf{h}_{ij}, \\
\mathbf{v}_{ij} &= W_v \mathbf{h}_{ij}.
\end{align}

We learn a transformation $b(\cdot)$ and add this bias from similarity scores to the attention logits, which are computed with the standard attention formula.

\begin{equation}
e_{ij} =
\frac{\mathbf{q}_i^\top \mathbf{k}_{ij}}{\sqrt{d_k}}
+ b(s_{ij}),
\end{equation}

where $d_k$ is the dimensionality of the key vectors. The final aggregated evidence is then computed as

\begin{align}
\alpha_{ij} &=
\frac{\exp(e_{ij})}
{\sum_{t_l \in \mathcal{R}_i}\exp(e_{il})}, \\
\mathbf{h}_{e,i} &=
\sum_{t_j \in \mathcal{R}_i}
\alpha_{ij}\mathbf{v}_{ij}.
\end{align}

\paragraph{Evidence Gating and Classification.}
We utilize a learned gating mechanism to control the contribution of ticket evidence, since retrieved tickets may be irrelevant to the alert:

\begin{equation}
\mathbf{g}_i =
\sigma\left(
W_g[\mathbf{h}_{a,i};\mathbf{h}_{e,i}] + \mathbf{b}_g
\right),
\end{equation}

where $\sigma$ denotes the sigmoid function. The gated evidence
is concatenated with the original alert representation and passed
through a classification head:

\begin{align}
\mathbf{h}_i &=
[\mathbf{h}_{a,i};
\mathbf{g}_i \odot \mathbf{h}_{e,i}], \\
\hat{\mathbf{p}}_i &=
\operatorname{softmax}
\left(\operatorname{MLP}(\mathbf{h}_i)\right),
\end{align}

where $\odot$ denotes element-wise multiplication.

The classifier is trained using the maliciousness classification objective with retriever weights frozen. 

\FloatBarrier
\section{Results}
\label{sec:eval}

We evaluate the supervised methods on both retrieval and classification,
followed by an evaluation of retrieval-augmented classification and a
comparison with the LLM-based RAG baseline. We also conduct a SOC case
study to evaluate the relevance and usefulness of retrieved results.

\subsection{Supervised Results}
\label{sec:supervised_results}

We evaluate bidirectional retrieval between alerts and tickets using
Top-$k$ accuracy and mean reciprocal rank (MRR). The retrieval index
and queries are as described in section \ref{dataset_sec}, with queries
drawn exclusively from the test split. Classification metrics are
reported on the test split, focusing on the malicious class.
Table~\ref{tab:main_results} reports the results.

\begin{table}[H]
\centering
\caption{Bidirectional retrieval and test classification. TG denotes
ticket gradients. Top-$k$ accuracy is reported as a percentage.}
\label{tab:main_results}
\small
\setlength{\tabcolsep}{4pt}
\begin{adjustbox}{max width=\linewidth}
\begin{tabular}{@{}ll ccc ccc cccc@{}}
\toprule
& & \multicolumn{3}{c}{\textbf{Alert$\rightarrow$Ticket}}
& \multicolumn{3}{c}{\textbf{Ticket$\rightarrow$Alert}}
& \multicolumn{4}{c}{\textbf{Classification}} \\
\cmidrule(lr){3-5}\cmidrule(lr){6-8}\cmidrule(lr){9-12}
\textbf{Model} & \textbf{Init}
& \textbf{T-1} & \textbf{T-5} & \textbf{MRR}
& \textbf{T-1} & \textbf{T-5} & \textbf{MRR}
& \textbf{Acc} & \textbf{F1$_{\text{mal}}$}
& \textbf{P$_{\text{mal}}$} & \textbf{R$_{\text{mal}}$} \\
\midrule
\multicolumn{12}{l}{\textit{Dual-Path}} \\
\multirow{2}{*}{Modern, 3L, TG}
& Off-shelf & 23.26 & 38.07 & 0.2866 & 62.77 & 77.04 & 0.6814
& 0.96 & \textbf{0.79} & \textbf{0.76} & 0.82 \\
& MLM & \textbf{23.29} & 38.29 & 0.2877 & 62.31 & 76.10 & 0.6758
& 0.95 & 0.77 & 0.73 & 0.81 \\
\addlinespace[2pt]
\multirow{2}{*}{Modern, 3L, TG, High Contrast}
& Off-shelf & 23.26 & 38.06 & 0.2867
& \textbf{62.90} & 76.75 & \textbf{0.6818}
& 0.96 & 0.78 & 0.73 & 0.84 \\
& MLM & \textbf{23.29} & \textbf{38.39} & \textbf{0.2881}
& 62.72 & 76.84 & 0.6811
& 0.96 & 0.78 & 0.73 & 0.84 \\
\addlinespace[2pt]
Modern, 3L, High Contrast
& Off-shelf & 21.61 & 36.60 & 0.2710 & 59.85 & 76.45 & 0.6615
& 0.95 & 0.77 & 0.72 & 0.82 \\
Modern, 3L, Low Temp
& Off-shelf & 21.10 & 36.12 & 0.2659
& 60.04 & \textbf{78.12} & 0.6706
& 0.96 & 0.78 & \textbf{0.76} & 0.81 \\
Modern, 4L, TG
& Off-shelf & 23.07 & 37.79 & 0.2845 & 61.51 & 76.24 & 0.6713
& 0.96 & 0.78 & 0.73 & 0.83 \\
\midrule
\multicolumn{12}{l}{\textit{Single-Path}} \\
Multi-view & Off-shelf
& 17.31 & 31.30 & 0.2236 & 50.07 & 63.88 & 0.5527
& 0.96 & \textbf{0.79} & 0.74 & 0.86 \\
Asymmetric & Off-shelf
& 18.54 & 32.64 & 0.2365 & 51.63 & 64.52 & 0.5645
& 0.95 & 0.77 & 0.69 & 0.87 \\
\midrule
\multicolumn{12}{l}{\textit{Baselines}} \\
NeoBERT Classifier & Off-shelf
& 3.71 & 8.37 & 5.37 & 13.33 & 19.52 & 0.1557
& 0.95 & 0.77 & 0.70 & 0.86 \\
XGBoost + TF-IDF & ---
& \multicolumn{3}{c}{---} & \multicolumn{3}{c}{---}
& 0.94 & 0.75 & 0.66 & 0.87 \\
Random Forest + TF-IDF & ---
& \multicolumn{3}{c}{---} & \multicolumn{3}{c}{---}
& 0.95 & 0.75 & 0.67 & 0.86 \\
Logistic Regression + TF-IDF & ---
& \multicolumn{3}{c}{---} & \multicolumn{3}{c}{---}
& 0.93 & 0.70 & 0.57 & \textbf{0.89} \\
TF-IDF Retriever & ---
& 1.77 & 5.98 & 0.0322 & \multicolumn{3}{c}{---}
& \multicolumn{4}{c}{---} \\
\bottomrule
\end{tabular}
\end{adjustbox}
\end{table}

\paragraph{Retrieval.}
The dual-path models achieve the strongest retrieval performance,
reaching 23.3\% Top-1 and 38.4\% Top-5 (MRR 0.288) for
alert$\rightarrow$ticket retrieval and 62.9\% Top-1 for
ticket$\rightarrow$alert retrieval. Adding a fourth transformer layer
does not improve retrieval. The single-path models achieve 17--19\%
Top-1 alert$\rightarrow$ticket accuracy, while the NeoBERT classifier
trained without a retrieval objective achieves only 3.7\%.
Despite its competitive classification performance, TF-IDF achieves
only 1.77\% Top-1 accuracy. Term weighting alone appears insufficient
for cross-modal retrieval in this domain.

\paragraph{Classification.}
The neural models achieve 95--96\% accuracy and malicious-class F1
scores of 0.77--0.79 in Table~\ref{tab:main_results}. The TF-IDF
classifiers are competitive, achieving malicious-class F1 scores of
up to 0.75. We suspect that label noise and differences between the
training and test distributions account for some of the performance
limitations. Other work reports F1 scores exceeding
90\%~\cite{turcotte2025aact}, and ML4SOC identifies alert classification
as a disproportionately studied task~\cite{waschke2026ml4soc}.
We treat classification as a complementary objective to retrieval.

\paragraph{Ticket Injection.}
We ablate the concatenation of the predicted ticket embedding
$\mathbf{t}_p$ into the classification head by replacing it with a
zero vector, holding $\phi_{\text{trans}}$ and the contrastive loss
fixed. As shown in Table~\ref{tab:ablation}, injection has little
effect on alert$\rightarrow$ticket Top-1 accuracy (23.38\% vs.\ 23.40\%),
but improves malicious-class F1 from 0.74 to 0.79.

\begin{table}[H]
\centering
\caption{Ablations of ticket injection and encoder initialization.}
\label{tab:ablation}
\small
\setlength{\tabcolsep}{6pt}
\begin{adjustbox}{max width=\linewidth}
\begin{tabular}{@{}l cc cc c@{}}
\toprule
& \multicolumn{2}{c}{\textbf{Alert$\rightarrow$Ticket}}
& \multicolumn{2}{c}{\textbf{Ticket$\rightarrow$Alert}} & \\
\cmidrule(lr){2-3}\cmidrule(lr){4-5}
\textbf{Setting} & \textbf{T-1} & \textbf{MRR}
& \textbf{T-1} & \textbf{MRR} & \textbf{F1$_{\text{mal}}$} \\
\midrule
\multicolumn{6}{l}{\textit{Dual-Path}} \\
NeoBERT $[\mathbf{a};\mathbf{t}_p]$
& 23.38 & 0.2882 & 59.07 & 0.6529 & 0.79 \\
NeoBERT $[\mathbf{a};\mathbf{0}]$
& 23.40 & 0.2878 & 60.49 & 0.6670 & 0.74 \\
SecureBERT2.0
& 23.03 & 0.2838 & 63.50 & 0.6910 & 0.80 \\
\midrule
\multicolumn{6}{l}{\textit{Pretrained encoder (retrieval only)}} \\
ModernBERT-base
& 0.20 & 0.0037 & 0.27 & 0.0340 & --- \\
SecureBERT2.0-base
& 0.06 & 0.0010 & 0.08 & 0.0110 & --- \\
\bottomrule
\end{tabular}
\end{adjustbox}
\end{table}

\paragraph{SecureBERT2.0.}
Replacing NeoBERT with SecureBERT2.0 improves ticket$\rightarrow$alert
Top-1 accuracy from 59.07\% to 63.50\%, with little change in the
opposite direction (Table~\ref{tab:ablation}). Without contrastive
training, SecureBERT2.0 performs worse than ModernBERT-base in both
retrieval directions.

\paragraph{MLM Fine-Tuning.}
Domain-adaptive MLM pretraining of NeoBERT on SOC events does not
consistently improve retrieval. The Modern-head configurations show
little change in alert$\rightarrow$ticket Top-1 accuracy, with
malicious-class F1 remaining within 0.02 of the corresponding
off-the-shelf initialization. Differences in checkpoint-selection
policy between the two settings limit the conclusions we can draw
from this comparison.

\FloatBarrier
\subsection{Retrieval-Augmented Classification}
\label{sec:rag_classification_results}

We evaluate the retrieval-augmented classifier (RAC) using the knowledge base corpus, further excluding tickets associated with
the query alert or sharing its detection identifier. All classifiers
in Table~\ref{tab:rag_classifier_results} are evaluated on the same
14,596 test samples. For each model, we select the decision threshold
$\tau^*$ that maximizes malicious-class F1 on the validation split.

\begin{table}[H]
\centering
\caption{Classification performance at default and validation-optimized
thresholds. Precision, recall, and accuracy are reported at $\tau^*$.}
\label{tab:rag_classifier_results}
\small
\setlength{\tabcolsep}{5pt}
\begin{adjustbox}{max width=\linewidth}
\begin{tabular}{@{}lcccccccc@{}}
\toprule
\multirow{2}{*}{Model}
& \multirow{2}{*}{$\tau^*$}
& \multicolumn{4}{c}{Malicious Class}
& \multirow{2}{*}{Acc.}
& \multirow{2}{*}{PR-AUC}
& \multirow{2}{*}{ROC-AUC} \\
\cmidrule(lr){3-6}
& & Prec. & Rec. & F1 ($\tau=0.5$) & F1 ($\tau^*$)
& & & \\
\midrule
\multicolumn{9}{l}{\textit{Supervised Classification}} \\
ModernBERT
& .579 & .739 & \textbf{.839} & .771 & .786
& .957 & .833 & .965 \\
Multi-View Focal
& .853 & \textbf{.803} & .784 & \textbf{.791} & .794
& .962 & .836 & .964 \\
Dual-Path (Base, 3L)
& .616 & \textbf{.803} & .794 & .781 & .799
& .962 & .836 & .962 \\
Dual-Path (TG, Modern, 3L, High Contrast)
& .579 & .798 & .796 & .785 & .797
& .962 & .835 & .963 \\
Alert-Only Retriever
& .628 & .792 & .657 & .775 & .718
& .952 & .800 & .961 \\
\midrule
\multicolumn{9}{l}{\textit{Retrieval-Augmented Classification}} \\
Without Evidence ($K=0$)
& .660 & \textbf{.803} & .758 & .676 & .780
& .960 & .830 & .962 \\
With Evidence ($K=5$)
& .622 & .786 & .830 & .770 & \textbf{.807}
& \textbf{.963} & \textbf{.854} & \textbf{.969} \\
\bottomrule
\end{tabular}
\end{adjustbox}
\end{table}

\begin{figure}[H]
    \centering
    \includegraphics[width=0.95\linewidth]{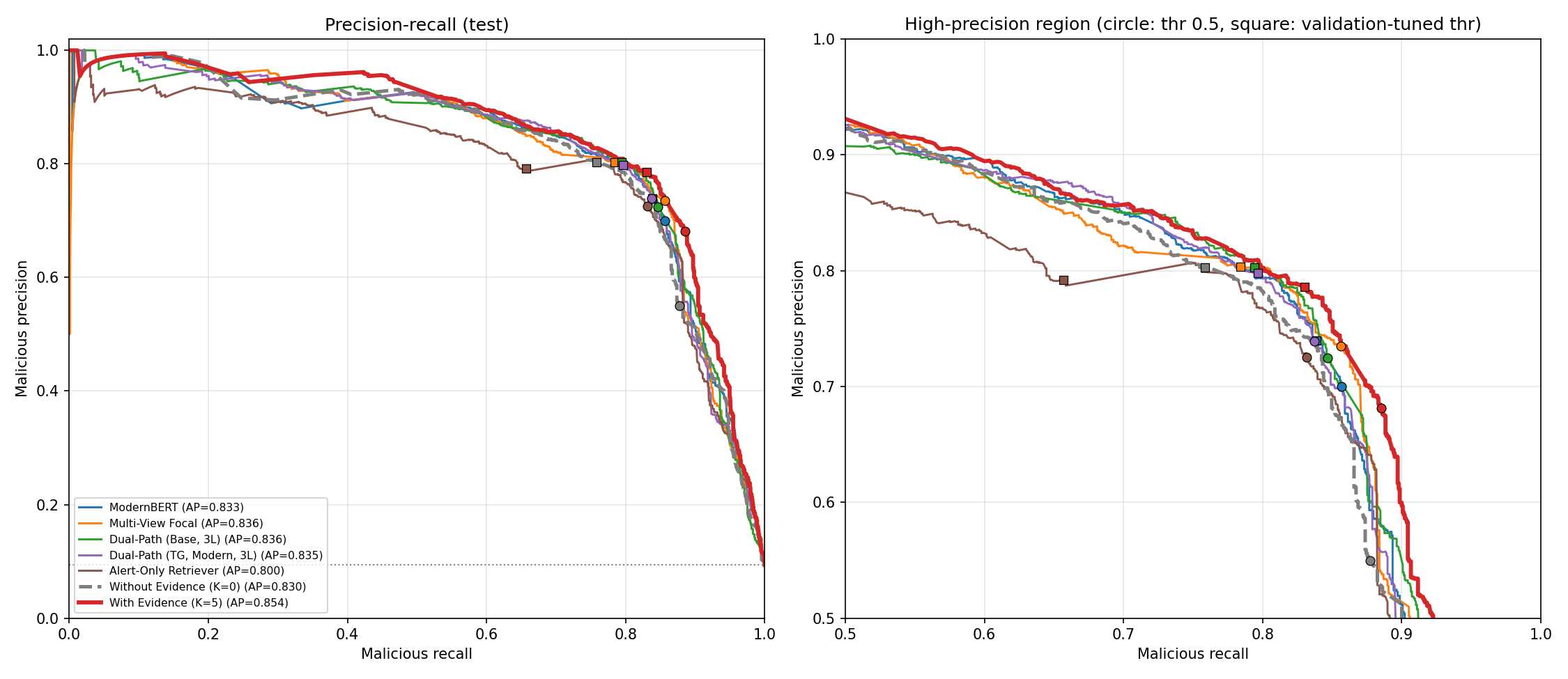}
    \caption{Precision-recall curves for the malicious class, with
    a magnified region on the right.}
    \label{fig:pr_curves}
\end{figure}

At the validation-optimized threshold, RAC achieves a malicious-class
F1 of 80.72\%, compared with 79.85\% for the strongest supervised
baseline. At the default threshold of 0.5, Multi-View Focal achieves
the highest F1. RAC also achieves the highest PR-AUC among the models
in Table~\ref{tab:rag_classifier_results}, increasing from 0.8362
for the three-layer dual-path baseline to 0.8543.
Figure~\ref{fig:pr_curves} shows the corresponding precision-recall
curves.

\paragraph{Effect of Retrieved Evidence.}
We vary the number of retrieved tickets supplied at inference time
while keeping the trained model fixed. With five retrieved tickets,
PR-AUC increases from 0.8299 to 0.8543
(Table~\ref{tab:rag_retrieval_depth}). A single retrieved ticket
accounts for most of this improvement, with diminishing returns
beyond three tickets.

\begin{table}[H]
\centering
\caption{Effect of retrieval depth at $\tau=0.5$.}
\label{tab:rag_retrieval_depth}
\small
\setlength{\tabcolsep}{7pt}
\begin{adjustbox}{max width=\linewidth}
\begin{tabular}{@{}cccccccc@{}}
\toprule
$K$ & Prec. & Rec. & F1 & PR-AUC & ROC-AUC
& ECE $\downarrow$ & Brier $\downarrow$ \\
\midrule
0  & .550 & .877 & .676 & .830 & .962 & .140 & .078 \\
1  & .690 & .874 & .771 & .851 & .967 & .076 & .045 \\
3  & .683 & .883 & .770 & .854 & .968 & .079 & .047 \\
5  & .681 & .885 & .770 & .854 & .969 & .080 & .047 \\
10 & .668 & .887 & .762 & .855 & .969 & .079 & .048 \\
\bottomrule
\end{tabular}
\end{adjustbox}
\end{table}

\FloatBarrier
\subsection{Comparison with a Retrieval-Augmented Generation Baseline}
\label{sec:rag}

As in the supervised retrieval experiments, exact-match retrieval measures whether the query alert's corresponding SOC ticket appears in the top-$k$ results. Table~\ref{tab:rag} reports the results.

\begin{table}[H]
\centering
\caption{LLM-based RAG baseline performance on the test set.}
\label{tab:rag}
\small
\setlength{\tabcolsep}{5pt}
\begin{adjustbox}{max width=\linewidth}
\begin{tabular}{@{}ccccc cccc@{}}
\toprule
\multicolumn{5}{c}{\textbf{Retrieval (Exact Match)}}
& \multicolumn{4}{c}{\textbf{Classification}} \\
\cmidrule(lr){1-5}\cmidrule(lr){6-9}
Top-1 & Top-3 & Top-5 & Top-7 & MRR
& Prec. & Rec. & F1 & Acc. \\
\midrule
7.37\% & 12.95\% & 13.53\% & 13.78\% & 0.099
& 0.25 & 0.56 & 0.34 & 0.91 \\
\bottomrule
\end{tabular}
\end{adjustbox}
\end{table}

\paragraph{Retrieval.}
The RAG retriever achieves 7.37\% Top-1 and 13.78\% Top-7 accuracy
(MRR 0.099). The supervised dual-path model achieves 23.3\% Top-1
accuracy, approximately three times that of the RAG retriever.

\paragraph{Classification.}
The RAG pipeline achieves 90.5\% accuracy and a malicious-class F1 of 0.34 (precision 0.25, recall 0.56). The classification prompt favors false alarms over missed detections. Of the 980 false positives, we find that 200 of them originate from the same activity despite benign analyst verdict, suggesting some cases may be mislabeled in the dataset. Differences in class prevalence following RAG-specific filtering can interfere with direct comparisons of precision and F1 with the supervised approaches, however the difference seen is very large.

\paragraph{Cost.}
Processing 71,377 records took 9 hours and 22 minutes with 25 concurrent
workers. The test set of 12,933 records took 1 hour and 25 minutes.
Each alert requires two LLM API calls, introducing considerable
inference overhead at scale.

RAG can incorporate new investigation tickets without retraining and
leverage an LLM's existing knowledge when labeled training data is
limited. Its classification performance, however, depends on the
relevance of the retrieved evidence.

\FloatBarrier
\subsection{SOC Case Study}
\paragraph{Setup.}
We conduct a case study with three SOC analysts on the IBM CISO team. This case study seeks to demonstrate practical application, and also to provide support that the MRR metrics are more meaningful in comparison rather than absolute magnitude, as hypothesized in the results section. We select a representative sample of 30 candidates for each model. The analysts are presented panels where, on the left, they see a singular alert or ticket, and on the right, a list of five retrieved tickets or alerts respectively. They are asked to score the results from very unrelated (1) to very related (5) and very unuseful (1) to very useful (5), where usefulness is described as "results that will assist in providing leads for investigation". They progress through all 150 total samples without knowing which results came from which model. The same samples are used for every model, and each analyst has the same exact setup. The analysts are independent from the authors of this paper.

\paragraph{Analysis.}
The Dual-Path approach performed the strongest overall, with every example resulting in at least one relevant retrieval. TF-IDF's performance was surprisingly strong. This is likely due to shared information in the samples between modalities such as host names, IP addresses, and other identifying information that can still result in a retrieval considered as 'useful' or 'relevant' subjectively. This result further supports that nominal MRR scores are not fully representative of the model's capabilities. In future work, one may also investigate the problem instead with a comparative approach; in other words, posing the question \textit{which of these results do you prefer?}.

\begin{table}[h!]
\centering
\setlength{\tabcolsep}{4pt}
\caption{SOC case study. Three analysts rated retrieved results on a 1--5
scale for relatedness (Rel) and usefulness (Use). Rel@4+ and Use@4+ report the
share of cases scored $\geq 4$; Rel$>$1 the share with at least one related
result. Dual-Path is our best retriever, evaluated in both directions; RAG
retrieves alert$\rightarrow$ticket only.}
\label{tab:casestudy}
\begin{tabular}{@{}l c cc cc c@{}}
\toprule
\textbf{Model} & \textbf{N} & \textbf{Rel} & \textbf{Use} & \textbf{Rel@4+} & \textbf{Use@4+} & \textbf{Rel$>$1} \\
\midrule
\multicolumn{7}{l}{\textit{Alert$\rightarrow$Ticket}} \\
Dual-Path & 30 & \textbf{4.77} & \textbf{4.63} & \textbf{96.7\%} & \textbf{90.0}\% & \textbf{100.0\%} \\
RAG              & 30 & 3.93 & 3.67 & 83.3\% & 66.7\% & 96.7\% \\
TF-IDF           & 30 & 3.67 & 3.43 & 70.0\% & 56.7\% & 73.3\% \\
\midrule
\multicolumn{7}{l}{\textit{Ticket$\rightarrow$Alert}} \\
Dual-Path & 30 & \textbf{4.73} & \textbf{4.73} & \textbf{96.7\%} & \textbf{93.3\%} & \textbf{96.7\%} \\
TF-IDF           & 30 & 4.27 & 4.17 & 83.3\% & 76.7\% & 86.7\% \\
\bottomrule
\end{tabular}
\end{table}

\section{Conclusion}
\label{sec:conclusion}

 In this work, we investigated whether learned representations can connect these two sources of information by supporting both alert classification and the retrieval of relevant SOC tickets. We establish that a contrastively optimized retriever jointly trained for classification outperformed baselines, and using said retriever for a RAC model with historical investigative evidence shows promise as well.

Our results suggest that off-the-shelf encoders, including models pretrained on security-related data, do not consistently generalize without additional training. The proposed dual-path approach addresses this limitation by learning a shared representation that improves retrieval performance while maintaining strong classification results. Beyond classification, this representation allows analysts to examine historical investigations associated with a new alert, providing additional context for understanding model predictions.

In our comparisons against the RAG, the supervised methods generally demonstrate better performance for much cheaper inference cost. We support that RAG approaches are worthwhile for cold-start environments, but with the presence of labeled data, is currently not necessary.

Our evaluation further suggests that lexical similarity alone is insufficient to capture the relationships between security alerts and their corresponding SOC investigations. Although this work focuses on bidirectional retrieval between low-level alerts and high-level SOC investigation tickets, the same approach could be extended to other security telemetry sources, including broader SIEM logs. One possible extension is to incorporate an additional transformer head to learn representations for these different telemetry types within the same embedding space.

\section*{Acknowledgments}

We thank Joshua Guajardo, Gus Medrano, and Stephen Clubb of the IBM SOC team for their expertise and dedication to performing the case study for this work. We disclaim a controlled use of AI tools to accelerate some of the tedious coding tasks, and polishing some portions of prose in this paper.

\section{Ethical considerations}
Retrieval models such as the ones we propose in this paper can be used to expedite human-guided investigation by providing support in surfacing data. While this particular work does not discuss directly exploitable techniques, further discussions should be had about automated decision-making built on top of machine learning models or agents that deploy them as tools. 
While this technology can fill potentially missed gaps in investigates and improve triage times, over-reliance on results from such tools could have the opposite effect, leading SOC teams to live in the blind-spot of these models. 
Our dataset consists of proprietary internal security tickets and EDR alerts containing sensitive operational detail; it was handled under the organization's existing data-governance controls, is not released, and was accessed only by
authorized personnel for this study. The blind analyst evaluation was conducted with members of the security team as part of their professional role, on internal data, with no personal or third-party data collected. Finally, while retrieval over incident history is a defensive capability, that the same mechanism can be used to surface sensitive information, should access control systems surrounding the infrastructure be insufficient.

\bibliographystyle{unsrt}  
\bibliography{references}

\end{document}